\documentclass[10pt,conference]{IEEEtran}

\usepackage[T1]{fontenc}
\usepackage[utf8]{inputenc}
\usepackage{newunicodechar}
\usepackage{tipa}
\newunicodechar{ə}{\textipa{@}}
\usepackage{booktabs}
\usepackage{array}
\usepackage{url}
\usepackage{balance}
\usepackage[table]{xcolor}
\usepackage{tikz}
\usetikzlibrary{positioning,arrows.meta}
\usepackage{fontawesome5}
\usepackage{accsupp}
\newcommand{\icon}[1]{\BeginAccSupp{method=plain,ActualText={}}#1\EndAccSupp{}}
\usepackage[most]{tcolorbox}
\usepackage[hidelinks]{hyperref}
\hypersetup{pdfauthor={Daniel Russo},pdftitle={When AI Writes the Code: Rethinking the Software Engineering Curriculum},
  pdfsubject={Competencies for AI-assisted software development in software engineering education},
  pdfkeywords={software engineering education, generative AI, AI-assisted software development, competencies, curriculum design, human oversight, SWEBOK, CS2023, systematic literature review, syllabus analysis}}

\definecolor{steframe}{gray}{0.25}
\definecolor{steback}{gray}{0.94}
\tcbset{stebase/.style={enhanced, sharp corners, boxrule=0.5pt,
  colframe=steframe, colback=steback, left=3pt, right=3pt, top=1pt, bottom=1pt,
  before skip=2pt, after skip=2pt, fontupper=\small}}
\newcommand{\steResearchQuestionBox}[1]{%
  \begin{tcolorbox}[stebase]#1\end{tcolorbox}}
\newcommand{\steSummaryBox}[2]{%
  \begin{tcolorbox}[stebase, title={#1}, colbacktitle=steframe, coltitle=white,
    fonttitle=\small\bfseries, toptitle=0pt, bottomtitle=0pt]#2\end{tcolorbox}}
\newcommand{\steAnswerBox}[2]{\begin{tcolorbox}[stebase, borderline west={2.5pt}{0pt}{steframe}]\icon{\faClipboardCheck}\ \textbf{Answer to #1.} #2\end{tcolorbox}}
\newcommand{\steTaskBox}[3]{%
  \begin{tcolorbox}[stebase, bicolor, colback=white, colbacklower=steback, title={#1},
    colbacktitle=steframe, coltitle=white, fonttitle=\footnotesize\bfseries, toptitle=1pt, bottomtitle=1pt,
    top=3pt, bottom=3pt, middle=3pt, height=78mm, space to upper, fontlower=\small]#2\tcblower #3\end{tcolorbox}}
\newcommand{\finding}{\icon{\faLightbulb[regular]}~}
\newcommand{\implication}{\icon{\faHandPointRight[regular]}~}

\newcommand{\rqonea}{RQ1a}
\newcommand{\rqoneb}{RQ1b}
\newcommand{\rqtwo}{RQ2}
\newcommand{\rqthree}{RQ3}
\newcommand{\artifacturl}{https://doi.org/10.5281/zenodo.25423870}

\begin{document}

\title{When AI Writes the Code:\\ Rethinking the Software Engineering Curriculum}

\author{\IEEEauthorblockN{Daniel Russo}
\IEEEauthorblockA{Department of Computer Science, Aalborg University, Copenhagen, Denmark\\
daniel.russo@cs.aau.dk}}

\maketitle

\begin{abstract}
What should a software engineering course teach students who develop software with AI assistants? The established curriculum guidance offers instructors only partial help, and we are not aware of a software engineering textbook that organises its teaching around current AI-native challenges. This paper supports curriculum development by providing evidence from existing practice and the body of knowledge. To do so, we first performed a systematic literature review of empirical studies of AI-assisted software development. We identified fourteen competencies, such as verifying AI-generated code against its requirements, judging whether AI-generated tests exercise the specified behaviour, or deciding whether to repair or rewrite generated code. We interpret twelve of the fourteen as forms of human oversight. Second, we checked whether the reference curricula already include them. Neither SWEBOK v4 nor CS2023 lists any of the AI-specific competencies among its topics or learning outcomes, although CS2023's separate guidance on generative AI discusses verification and code comprehension. Third, we analysed the learning objectives and teaching topics of 109 globally distributed software engineering courses. Only ten courses state any of the fourteen competencies, and only six link one to AI. Eight competencies are stated in no course. Meanwhile, 26 courses publish a policy on AI use, so students are more often told whether they may use AI than what they should learn to do with it. Finally, we propose, for each competency, an existing topic under which it could be taught in the current curricular framework, along with two assessment tasks and learning outcomes worded for a syllabus. These proposals give instructors and curriculum committees a concrete place to start.
\end{abstract}

\begin{IEEEkeywords}
software engineering education, generative AI, AI-assisted software development, competencies, curriculum design, human oversight, SWEBOK, CS2023, systematic literature review, syllabus analysis
\end{IEEEkeywords}

\section{Introduction}
\label{sec:intro}

Instructors of software engineering now face a practical question: what should a course teach students who write code with AI coding assistants? Part of the answer is familiar: testing programs against requirements, reviewing others' code, and managing versions are established topics. But an assistant changes students' work. Suppose a student opens a pull request for an assistant-generated feature, and the continuous-integration build passes. Before merging it, a reviewer must decide whether the code meets the requirement, whether the generated tests check the specified behaviour or merely pass, and, if a defect appears, whether to fix it locally, rewrite the module, or prompt the assistant again. Professional engineers face the same decisions and remain accountable for every change they approve.

Studies of developers document these activities, including verifying code they did not write and refining the context a generator needs \cite{barke2023, tabarsi2026, santana2025}. In some repositories, developers also disclose what the tool contributed \cite{kashif2026, xiao2026}. Studies of students suggest these skills are difficult to learn. In a controlled library-upgrade study, graduate students often failed to apply familiar engineering practices while working with a large language model (LLM) \cite{sousa2026}. Novice developers struggle to evaluate and challenge output that seems plausible \cite{ferino2026}. Students who started with an LLM-generated domain model retained, on average, 67 per cent of its incorrect classes \cite{bragilovski2026}.

Where can an instructor find an answer? Course design usually draws on three sources. Community reference documents, chiefly the \emph{Guide to the Software Engineering Body of Knowledge} (SWEBOK v4) \cite{swebok4} and \emph{Computer Science Curricula 2023} (CS2023) \cite{cs2023}, describe what graduates should know. Textbooks translate that knowledge into teachable material, while other courses' syllabi show what colleagues have chosen to teach. At present, textbooks offer little guidance on this question. Standard software engineering textbooks were published in their current editions before generative coding assistants became part of practice \cite{sommerville2016, pressman2020}. More recent books introduce prompt engineering for software projects \cite{jalote2025} or the use of generative AI in programming \cite{laaksonen2026}, but we are not aware of a software engineering textbook that organises its teaching around current AI-native challenges. Earlier studies of syllabi have examined what courses allow students to do with AI, what courses designed around AI teach, and whether courses cover the prompting skills employers advertise (Section~\ref{sec:related}). Less is known about whether ordinary software engineering courses and the reference documents behind them specify what students should learn. Yet instructors and curriculum committees consult these documents when revising a course.

This paper answers the instructor's question in four steps, one for each research question. First, a systematic literature review identifies the competencies supported by empirical studies of AI-assisted development, showing us what to teach. Second, we check whether SWEBOK v4 and CS2023 state these competencies. Third, we examine whether current courses state them in their teaching topics and learning objectives, drawing on 109 software engineering courses from 29 countries and territories. For both checks, we apply the same test: does the text ask students to perform the competency? Finally, we suggest where each competency could be taught and illustrate how to assess two of them. In this way, the paper aims to support curriculum development with evidence that instructors and curriculum committees can act on.

\steResearchQuestionBox{\icon{\faQuestionCircle}\ \textbf{\rqonea{}.} \textit{Which competencies for AI-assisted development are identified in the reviewed literature?}\\[1pt]
\icon{\faQuestionCircle}\ \textbf{\rqoneb{}.} \textit{How are these competencies represented in SWEBOK v4 and CS2023?}\\[1pt]
\icon{\faQuestionCircle}\ \textbf{\rqtwo{}.} \textit{Which competencies are explicitly stated in the sampled software engineering course documents?}\\[1pt]
\icon{\faQuestionCircle}\ \textbf{\rqthree{}.} \textit{Which existing topics provide plausible locations for teaching these competencies?}}

Section~\ref{sec:related} introduces the reference documents and related work, Section~\ref{sec:method} the method and Section~\ref{sec:results} the results. Section~\ref{sec:discussion} examines what instructors could add to their courses, with two assessment tasks, and Section~\ref{sec:threats} discusses the threats to validity. We conclude with Section~\ref{sec:conclusion}, which outlines future work.

\section{Background and Related Work}
\label{sec:related}

\subsection{SWEBOK v4 and CS2023}
\label{sec:guidelines}
Two community documents guide most decisions about what software engineering graduates should know. Instructors consult them when designing courses, while accreditation bodies use them to review programmes. The documents serve different purposes. SWEBOK v4 \cite{swebok4} describes the knowledge the profession generally accepts across 18 knowledge areas (KAs): 15 cover engineering activities, such as Requirements, Construction, and Testing, and 3 cover foundations. It underpins certification and accreditation. We analysed the v4.0a text retrieved on 12 August 2026. CS2023 \cite{cs2023}, the joint ACM, IEEE-CS, and AAAI guideline, is written for undergraduate programmes. Its Body of Knowledge divides computing into 17 knowledge areas and 162 knowledge units (KUs). Each topic falls into one of three tiers: CS Core (required of every graduate), KA Core (expected when an area is emphasised), or Non-core. Each unit also lists illustrative learning outcomes. The Software Engineering (SE) area has 9 units and 6 CS Core hours. Other areas named below are Artificial Intelligence (AI), Security (SEC), Foundations of Programming Languages (FPL), Specialized Platform Development (SPD), and Society, Ethics and the Profession (SEP).

\subsection{Competency-Based Curricula}
CC2020 and CS2023 define a competency as the knowledge, skills, and dispositions a person applies to a task \cite{cc2020, cs2023}. We express each competency as an action a graduate should be able to perform, at roughly the scale of a CS2023 learning outcome, for example, ``judge whether AI-generated tests exercise the behaviour they claim to''. The reference documents operate at a broader level: SWEBOK lists topics, while CS2023 offers illustrative outcomes and leaves programmes to select the tasks. A broad topic such as software testing can therefore encompass a narrow competency without naming it. Consider test adequacy. A testing course teaches students to design tests against coverage criteria and a specification. Assessing a suite produced by an assistant is a different task. The student did not design the suite, which may pass without exercising the required behaviour, and must determine what the passing result actually demonstrates.

For this reason, we ask three separate questions about each document. Does one of its topics or learning outcomes ask students to perform the competency, in which case we say the document \emph{states} it (\rqoneb{})? If not, does its broader guidance \emph{discuss} the capability? And which existing topic could serve as a \emph{location} for teaching it (\rqthree{})? For example, CS2023's unit on software validation could accommodate checking generated code, although none of its outcomes mentions AI tools. The first question sets a high bar, so documents organised around topic headings can be expected to meet it only rarely.

\subsection{Related Work}

\begin{table}[t]
\caption{The closest prior studies of curricula and AI use in computing education: what each asks, what evidence it uses, and how it relates to this study.}
\label{tab:related}
\centering
\scriptsize
\setlength{\tabcolsep}{2.5pt}
\renewcommand{\arraystretch}{1.0}
\rowcolors{2}{white}{gray!15}
\begin{tabular}{@{}>{\raggedright\arraybackslash}p{0.19\columnwidth}>{\raggedright\arraybackslash}p{0.38\columnwidth}>{\raggedright\arraybackslash}p{0.38\columnwidth}@{}}
\toprule
Study & Question and evidence & Relation to this study \\
\midrule
Kassab \cite{kassab2026prompt} & Demand and supply of prompting skills; job advertisements, course descriptions, SWEBOK knowledge areas & Closest comparator; concerns prompting, matched at the level of knowledge areas \\
Geng et al.\ \cite{geng2026syllabi} & What AI-dedicated courses teach; materials of 23 upper-division courses selected for addressing generative AI (preprint) & Describes dedicated provision; our sample did not require a mention of AI \\
Ali et al.\ \cite{ali2025policies} & Generative-AI policies; 98 computing syllabi from 54 US research universities & Precedent for our policy variable; learning outcomes are not coded \\
Jokisch et al.\ \cite{jokisch2025} & Coverage of the ISTQB foundation syllabus; 1,552 testing-related modules at 162 German institutions & Precedent for coding modules against an external syllabus \\
Barrett et al.\ \cite{barrett2025} & Content and depth of Swedish testing courses; lecturer survey & Lecturers report course content; no mapping to a reference document \\
Pang et al.\ \cite{pang2020seet} & DevOps education; course descriptions from 39 institutions, interviews & Descriptions often do not show how a topic is taught, the limit we also face \\
Washizaki et al.; Pereira et al.; Vierhauser et al.\ \cite{washizaki2023,pereira2024,vierhauser2024} & Training needs, a prompt catalogue and AI applications, organised with SWEBOK v4 or CS2023 & The reference documents organise the material; course documents are not coded \\
Evain et al.\ \cite{evain2026} & 23 programme competencies mapped to knowledge topics across frameworks (preprint) & A comparable mapping instrument; AI-assisted development is not its object \\
Fein et al.; Sousa et al.; G\textipa{@}ruslu et al.; Aljedaani et al.\ \cite{fein2026,sousa2026,garuslu2026,aljedaani2026} & One course concept, 68 students; a controlled library-upgrade study; redesigned testing assignments and a new degree programme; an instructor survey on AI ethics & Evidence on teaching and learning at single sites or from instructors \\
\midrule
This study & Competencies derived from studies of practice, sought in SWEBOK v4, CS2023 and 109 courses chosen whether or not they mention AI & One test applied to both reference documents and to the courses \\
\bottomrule
\end{tabular}
\end{table}

Table~\ref{tab:related} lists the closest prior studies, three of which are particularly close to ours. Ali et al.~analysed what 98 computing syllabi permit students to do with generative AI \cite{ali2025policies}. Geng et al.~analysed what 23 courses that explicitly address generative AI in software engineering aim to teach \cite{geng2026syllabi}. Kassab compared job advertisements requiring prompting skills with course descriptions from leading computer science programmes, mapping both to SWEBOK knowledge areas \cite{kassab2026prompt}. We ask a different question: do ordinary software engineering courses, whether or not they mention AI, state what practice requires? Because our sample includes courses that never mention AI, we cannot compare our proportions with theirs.

Course studies show what such teaching can look like. Fein et al.~grade the development process and a reflective report alongside the final code \cite{fein2026}, while G\textipa{@}ruslu et al.~integrate output-validation tasks and peer review of AI artefacts into assignments for a testing course \cite{garuslu2026}. Kästner and Kang frame engineering concepts as decisions students make in systems containing AI components \cite{kaestner2020seet}. Documentary studies, in turn, reveal the limits of what syllabi disclose. Pang et al.~found that course descriptions mentioning testing often leave unclear whether test automation is taught \cite{pang2020seet}, a limitation we share. Finally, Jokisch et al.~coded modules against an external syllabus \cite{jokisch2025}, and Evain et al.~mapped programme competencies to knowledge topics \cite{evain2026}. We adapt their instruments.

\steSummaryBox{\icon{\faSearch}\ Summary and Research Gap}{Earlier studies examine what syllabi permit students to do with AI, what AI-focused courses teach, and how courses cover the prompting skills employers seek. We are not aware of a study that tells instructors of ordinary software engineering courses which competencies AI-assisted software development requires, and whether the reference documents and current courses already state them.}

\section{Research Methodology}
\label{sec:method}

\subsection{Systematic Literature Review (\rqonea{})}
\label{sec:method-frame}

Our review searched the literature using two methods. For most venues, we screened every paper published during the period. For journals whose full contents could not be listed, we ran keyword queries. The review draws on the methods discussed by Kitchenham and Brereton \cite{kitchenham2013} and Zhang et al.\ \cite{zhang2011}. We report the process stage by stage, following Daun et al.\ \cite{daun2023}. Before extraction began, the protocol established the inclusion criteria, extraction fields, and retention rule. Its dated amendments, including an extension of the search on 21 August 2026, are in the replication package.

\emph{Inclusion criteria.} We included peer-reviewed empirical studies of AI-assisted and agentic software development published from 2023 to 2026, and from 2022 for human--computer interaction (HCI) and programming-language venues. Studies had to examine people, such as developers, students or teams, or real artefacts of their work with AI, such as repository traces, conversation logs or agent-authored pull requests. We excluded model-performance benchmark studies, position and vision papers, doctoral plans, and tool papers without empirical evaluation. We flagged secondary studies. Only peer-reviewed work with a DOI resolving through Crossref counted as evidence; this restriction may have biased selection (Section~\ref{sec:threats}). The DORA research programme publishes its method without peer review \cite{dora2025}, so we entered it under a separate category.

\emph{Classification of sources.} We grouped sources by who was studied, regardless of venue. \emph{Practice studies} examine practitioners or artefacts of their work with AI tools, while \emph{education studies} examine students or novices. DORA, a practitioner programme with a published method, forms a third group. Because our question concerns decisions made in software development, every competency needed support from at least one practice study or DORA. Student studies published in software engineering, HCI and programming-language venues also provided evidence about those decisions and about what students find difficult. We used education venues mainly to locate related work and did not extract competencies from their full texts. This choice may have caused us to miss classroom evidence and some studies of practitioners. Education research informs the assessment tasks in Section~\ref{sec:disc-tasks}.

\begin{table*}[t]
\caption{The fourteen competencies for AI-assisted software development, in the order of a development task, with the evidence behind them and the course items that state them. \emph{Sources}: distinct sources linked to the competency, before overlapping evidence is grouped. \emph{Measured}: excerpts in which the source measured the behaviour, out of all excerpts for the competency; the rest are reported, recommended or cited, and they include contrary observations. \emph{Items} and \emph{Courses}: matches among the 1,816 items of 109 courses. A source, item or course can count in more than one row. The replication package gives the full wording of each competency and maps these identifiers to its own codes.}
\label{tab:frame}
\centering
\small
\setlength{\tabcolsep}{4.5pt}
\rowcolors{2}{white}{gray!15}
\begin{tabular}{@{}llcccc@{}}
\toprule
ID & Competency (action and object) & Sources & Measured & Items & Courses \\
\midrule
\rowcolor{white}\multicolumn{6}{@{}l}{\emph{Before generation}} \\
\mbox{C-01} & Decide whether to use an AI assistant for an activity, which one, and when not to & 34 & 11/49 & 7 & 5 \\
\mbox{C-02} & Decompose a task into parts that an assistant can complete and a human can check & 14 & 3/16 & 0 & 0 \\
\mbox{C-03} & Protect proprietary, personal and client-confidential material when supplying context & 12 & 1/16 & 0 & 0 \\
\rowcolor{white}\multicolumn{6}{@{}l}{\emph{During generation}} \\
\mbox{C-04} & Compose and iteratively refine the prompt and context needed to obtain usable output & 40 & 27/77 & 1 & 1 \\
\mbox{C-05} & Write code, documentation and instructions that an AI assistant or agent can use & 3 & 0/3 & 0 & 0 \\
\mbox{C-06} & Recognise that further prompting is unlikely to improve the result, and change approach & 11 & 2/11 & 0 & 0 \\
\rowcolor{white}\multicolumn{6}{@{}l}{\emph{After generation}} \\
\mbox{C-07} & Verify that AI-produced code does what the task requires before it enters the codebase & 44 & 31/101 & 2 & 2 \\
\mbox{C-08} & Judge whether AI-generated tests exercise the behaviour they claim to & 12 & 5/18 & 0 & 0 \\
\mbox{C-09} & Detect security weaknesses in AI-generated code before it reaches production & 13 & 15/39 & 1 & 1 \\
\mbox{C-10} & Match the scrutiny given to AI output to its reliability and the stakes & 33 & 15/50 & 1 & 1 \\
\mbox{C-11} & Read and explain code written by others, well enough to maintain and debug it & 21 & 6/31 & 5 & 5 \\
\mbox{C-12} & Adapt generated code to the conventions, architecture and constraints of its project & 20 & 15/33 & 0 & 0 \\
\mbox{C-13} & Decide whether to repair generated code or discard it and write the code oneself & 8 & 3/9 & 0 & 0 \\
\mbox{C-14} & Record the AI contribution so later readers can trace it, and remain answerable for it & 21 & 10/42 & 0 & 0 \\
\midrule
 & \textbf{Total (sources, items and courses counted once)} & \textbf{69} & \textbf{144/495} & \textbf{14} & \textbf{10} \\
\bottomrule
\end{tabular}
\end{table*}

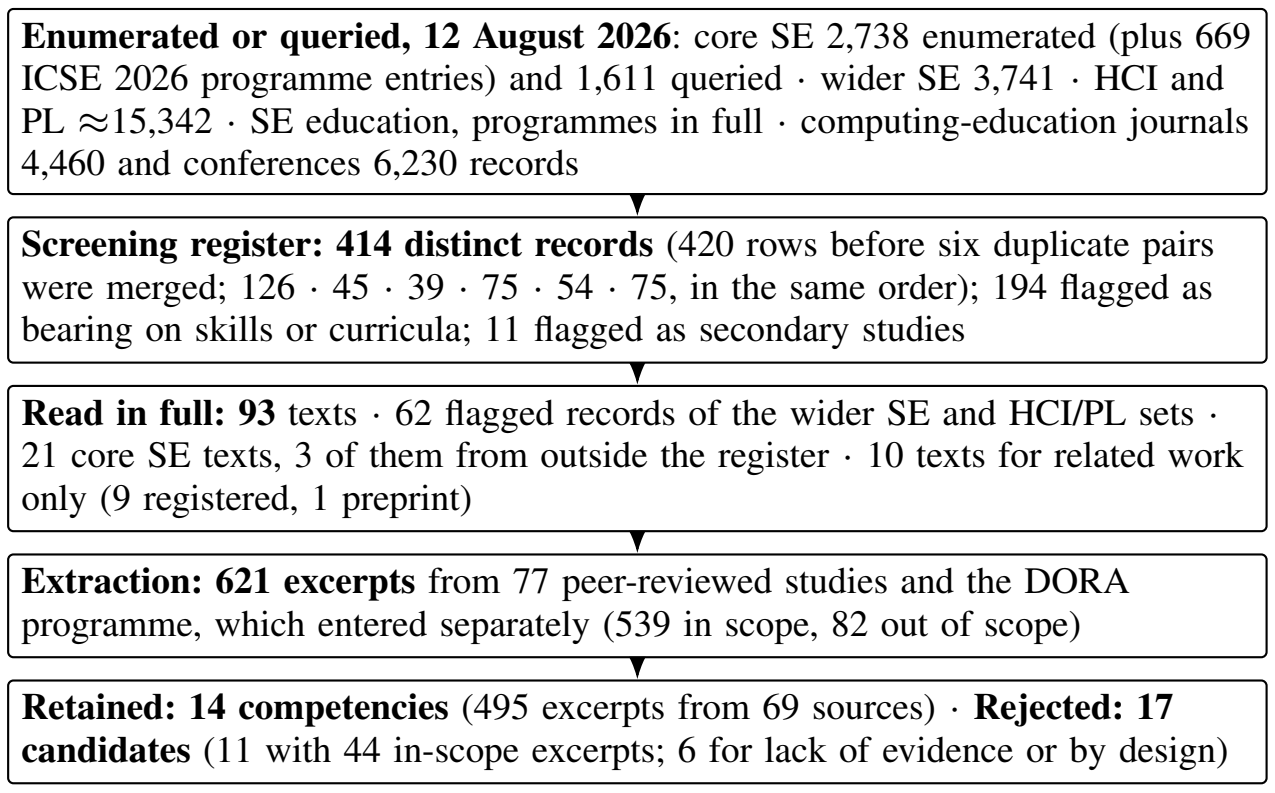
\begin{figure}[t]
\centering
\scriptsize
\begin{tikzpicture}[node distance=1.4mm, every node/.style={draw, rounded corners=1pt, align=left, inner sep=2.5pt, text width=0.92\columnwidth, font=\scriptsize}, arr/.style={-{Latex[length=1.5mm]}}]
\node (pop) {\textbf{Enumerated or queried, 12 August 2026}: core SE 2,738 enumerated (plus 669 ICSE 2026 programme entries) and 1,611 queried $\cdot$ wider SE 3,741 $\cdot$ HCI and PL $\approx$15,342 $\cdot$ SE education, programmes in full $\cdot$ computing-education journals 4,460 and conferences 6,230 records};
\node (inc) [below=of pop] {\textbf{Screening register: 414 distinct records} (420 rows before six duplicate pairs were merged; 126 $\cdot$ 45 $\cdot$ 39 $\cdot$ 75 $\cdot$ 54 $\cdot$ 75, in the same order); 194 flagged as bearing on skills or curricula; 11 flagged as secondary studies};
\node (ft) [below=of inc] {\textbf{Read in full: 93} texts $\cdot$ 62 flagged records of the wider SE and HCI/PL sets $\cdot$ 21 core SE texts, 3 of them from outside the register $\cdot$ 10 texts for related work only (9 registered, 1 preprint)};
\node (ext) [below=of ft] {\textbf{Extraction: 621 excerpts} from 77 peer-reviewed studies and the DORA programme, which entered separately (539 in scope, 82 out of scope)};
\node (out) [below=of ext] {\textbf{Retained: 14 competencies} (495 excerpts from 69 sources) $\cdot$ \textbf{Rejected: 17 candidates} (11 with 44 in-scope excerpts; 6 for lack of evidence or by design)};
\draw[arr] (pop) -- (inc); \draw[arr] (inc) -- (ft); \draw[arr] (ft) -- (ext); \draw[arr] (ext) -- (out);
\end{tikzpicture}
\caption{Study selection and evidence extraction in the systematic literature review of AI-assisted software development. Retrieval volumes are per venue set and overlap. Four full texts came from outside the register.}
\label{fig:flow}
\end{figure}

\emph{Search strategy.} The search covered six venue sets: core software engineering venues (ICSE, FSE, MSR, ESEM, TOSEM, TSE, EMSE, IEEE Software and JSS); wider software engineering venues (ASE, ICSME, SANER, ICPC, EASE, RE, the \emph{Requirements Engineering} journal, IST and CHASE); HCI and programming-language venues (CHI, CSCW, UIST, VL/HCC, OOPSLA, TOCHI and IJHCS); software engineering education venues (CSEE\&T, ICSE SEET and ICSE SEIS); and six journals and six conferences in computing education, all listed in the package. For every set except the core software engineering journals, we screened the full programme or index for the relevant period using lists of search terms. These \emph{term lists} are available in the replication package. Because the core journals could not be downloaded in full, we queried them using fifty search strings, which returned 1,611 records (Figure~\ref{fig:flow}).

\emph{Study selection.} We screened titles against the term lists, followed by abstracts where available. After merging six duplicate pairs with DOIs that differed only in capitalisation, the screening register contained 414 distinct records. Of these, 194 were flagged as addressing skills, competencies or curricula, and 11 as secondary studies. Two conference records without a verified DOI were excluded from extraction. A second sweep using a fresh term list across the 3,165 unmatched wider software engineering records returned twelve titles, none of which were in scope. We did not conduct snowballing because the complete programmes for every venue set except the core journals had already been screened.

\emph{Data extraction.} We read 93 full texts for three purposes. Sixty-two were flagged records from the wider software engineering set and the HCI and programming-language set, while 21 were core software engineering texts read for the competency set. Three of these 21 came from outside the register. They included an interview study of practising testers \cite{santana2025} and a mining study of self-admitted generative-AI use \cite{xiao2026}, which we admitted as recorded exceptions to the venue rule. The remaining ten texts were used only for the comparison in Section~\ref{sec:related}. Extraction from these texts and the DORA programme produced 621 \emph{excerpts} from 78 sources. An excerpt is a passage in which a source reports a behaviour, a difficulty, or a recommendation concerning work with AI tools. For each excerpt, we recorded the population studied and the type of evidence: whether the source measured the behaviour, reported it from participants, recommended it, or cited another source. We reconstructed 240 excerpts by rereading the sources on 15 August 2026. AI tools proposed another 374 excerpts for 62 records added on 21 August, and seven came from the interview study of testers. Of the 621 excerpts, 539 from 70 sources fell within the review's scope: what engineers must be able to do when working with AI tools.

\begin{figure}[t]
\centering
\begin{tikzpicture}[font=\scriptsize, src/.style={draw, rounded corners=1pt, align=left, inner sep=3pt, text width=0.435\columnwidth, minimum height=13mm}, arr/.style={-{Latex[length=1.5mm]}}]
\node[src] (a) {\textbf{Interviews with practitioners}~\cite{santana2025}\\[1pt] Testers describe reviewing and validating the tests that an LLM drafts.};
\node[src, right=2mm of a] (b) {\textbf{Course assignment}~\cite{garuslu2026}\\[1pt] Students report whether AI-suggested test cases follow boundary-value principles.};
\path (a.south east) -- (b.south west) coordinate[midway] (m);
\node[draw, rounded corners=1pt, align=left, inner sep=3pt, fill=steback, text width=0.905\columnwidth, below=5mm of m, anchor=north] (c) {\textbf{C-08}\quad \textbf{Judge} whether AI-generated tests exercise the behaviour they claim to};
\draw[arr] (a.south) -- ++(0,-2.2mm) -| ([xshift=-1mm]c.north);
\draw[arr] (b.south) -- ++(0,-2.2mm) -| ([xshift=1mm]c.north);
\end{tikzpicture}
\caption{From studies to a competency, shown for \mbox{C-08}. Two of its 12 sources appear here. In all, 18 excerpts support it, five of them measured.}
\label{fig:synthesis}
\end{figure}
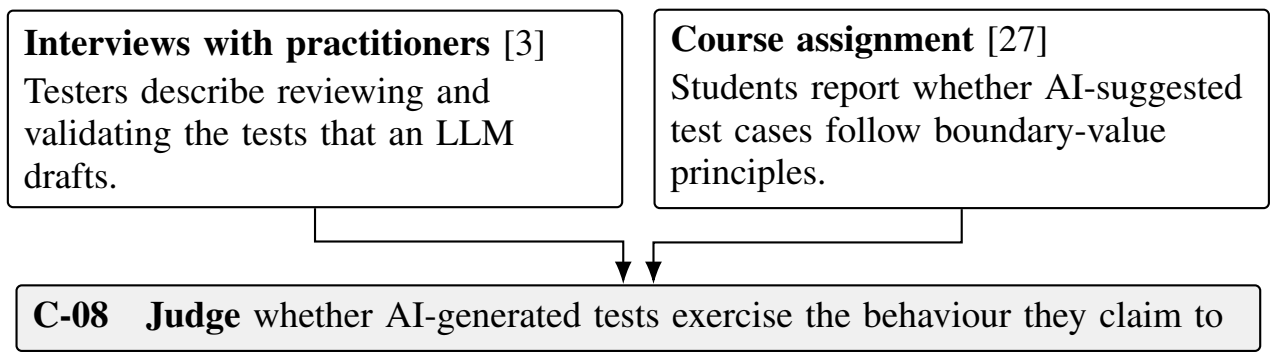

\emph{Data synthesis.} We grouped related excerpts and phrased each candidate competency as an action and its object. Figure~\ref{fig:synthesis} shows how two of the sources behind \mbox{C-08} contributed to its wording. A candidate qualified as a competency only when at least two independent sources supported it, including at least one practice study or DORA. Two papers analysing the same dataset counted as one source, as did a review and a primary study included in that review. This \emph{two-source rule} ensures that neither a single study nor the education literature alone determines what the set contains. Fourteen competencies met the rule; Table~\ref{tab:frame} lists them with their identifiers. They are based on 495 of the 539 in-scope excerpts, including both contrary and supporting observations. The remaining 44 excerpts belong to eleven rejected candidates. Six additional candidates were rejected for lack of evidence or by design decision, bringing the total to seventeen.

\subsection{Sampling and Segmentation of Syllabi (\rqtwo{})}
\label{sec:method-corpus}

A course qualified if it had a publicly accessible syllabus or course description listing its topics or learning objectives and was offered in 2025--26 or 2026--27 at a degree-granting institution. We included general software engineering courses and specialised courses such as requirements engineering, architecture and testing. We excluded introductory programming courses and project courses with no topic content. The criteria were consistent across countries, and we accepted pages in local languages (Section~\ref{sec:threats} discusses cross-country comparability).

We selected institutions purposively to capture variation in region, institution type and the place of courses in the curriculum. The North American list included research-intensive departments, Canadian universities, teaching-focused institutions and regional public universities. The European list also reflected variation in national catalogue systems. We extended the lists until we had at least 100 courses with a documented current offering. A mention of AI was never required for inclusion. Of 153 candidate courses, 23 lacked evidence of a current offering. Of the remaining 130, thirteen had a recorded URL that did not lead to the syllabus, and eight could not be retrieved publicly, as the package documents case by case.

The final corpus comprises \textbf{109 courses from 68 institutions in 29 countries and territories}: 59 in North America, 32 in Europe, 10 in Asia-Pacific and 8 elsewhere. The United States accounts for 48 courses. Fifty-two are core undergraduate courses, while 57 are advanced, elective or graduate courses.

We analysed each course document \emph{item} by item. An item is a single topic entry or learning objective, such as the topic entry ``Review teammates' code'' in a core undergraduate course (\mbox{U-0056}; the package calls items units). Seven written rules determined where an item begins and ends. An item begins with a bullet, a schedule cell or a sentence in an outcomes paragraph. We split a coordinated line only when its parts belonged to different reference topics, merged repeated statements within a document and used headings as context. The 109 documents yielded 1,170 topic entries and 646 learning objectives, for a total of \textbf{1,816 coded items}. We also registered 89 lines of AI-use policy regulating student conduct and kept them separate from the coding, bringing the archive to 1,905 records in total.

\subsection{Coding Procedure (\rqtwo{}, \rqthree{})}
\label{sec:method-coding}

We coded every item in two passes. In Pass~1, we mapped each item to both reference documents: one SWEBOK v4 knowledge area and one CS2023 knowledge unit, or marked it unmapped if no topic fit. In Pass~2, we assessed whether the item stated a competency from Table~\ref{tab:frame}. Most items stated none. We first coded all 1,816 items against eleven competencies. After the set expanded to fourteen, we recoded only the 71 items containing AI vocabulary from the term lists (Section~\ref{sec:threats}). Pass~1 was complete before Pass~2 began, but the same coder completed both, so the passes were not independent.

Two items illustrate the passes. The learning objective ``Evaluate the output of AI coding agents for correctness, security, and design quality'' (\mbox{U-0668}), from a core undergraduate course, maps to Software Quality in SWEBOK and SE-Validation in CS2023. It states \mbox{C-07}, verifying generated code, and \mbox{C-09}, checking it for security weaknesses. The topic entry ``Review teammates' code'' (\mbox{U-0056}) maps to the same two topics and states \mbox{C-11}, understanding code written by others. We coded \mbox{C-11} without requiring an AI reference because understanding unfamiliar code is the same activity whether it was written by a colleague or an assistant. The other thirteen competencies apply only when an AI tool is used.

\emph{Coding rule.} We applied the same rule to course items and to the topics and learning outcomes in the reference documents. A text states a competency when it names the competency's central action as something the student does or is assessed on. With the exception of \mbox{C-11}, the text or its heading must also refer to an AI tool used in development. Merely naming a technology or listing prompting as a topic is not enough; texts about building AI systems are out of scope. A line that only regulates what students may submit or must disclose counts as policy, while a graded activity involving an AI tool counts as teaching content. An outcome asking students to explain a tool's limitations counts for \mbox{C-01}, judging where an assistant is appropriate (\mbox{U-0581} is the codebook's example). For each competency and reference document, the package records the closest entry considered and the decision made.

\emph{Provenance of the codes.} The author made all final analytical decisions in both passes. AI tools segmented the syllabus pages and proposed a mapping, competency codes, a reason, and a confidence label for every item (Section~\ref{sec:threats}).

\section{Results}
\label{sec:results}

\subsection{Competencies for AI-Assisted Software Development (\rqonea{})}
\label{sec:rq1}

The reviewed literature supports fourteen competencies for AI-assisted software development (Table~\ref{tab:frame}). We number them in the order a development task proceeds, across three stages that a course can follow as well.

\emph{Before generation}, the engineer decides whether the task is suitable for an assistant (\mbox{C-01}), breaks it into units the assistant can complete and a reviewer can verify (\mbox{C-02}), and keeps proprietary code and personal data out of the prompt context (\mbox{C-03}).

\emph{During generation}, the engineer constructs and refines the prompt and its context (\mbox{C-04}), maintains the instruction files and documentation used by an assistant or agent (\mbox{C-05}), and recognises when a prompting loop has stopped converging (\mbox{C-06}).

\emph{After generation}, eight competencies concern the generated artefacts. The engineer verifies generated code against its requirement (\mbox{C-07}) and assesses what generated tests actually exercise (\mbox{C-08}). The code must also be reviewed for security vulnerabilities (\mbox{C-09}) and scrutinised in proportion to the change's risk (\mbox{C-10}). Finally, the engineer must understand code written by others (\mbox{C-11}), adapt generated code to the project's conventions and architecture (\mbox{C-12}), decide whether to repair or rewrite it (\mbox{C-13}), and record the assistant's contribution in the version history (\mbox{C-14}).

Several competencies extend established practice. Code review, testing and secure coding have long been taught. What changes is the code under review: it arrives in volume and reads fluently whether or not it is correct, making it hard for novices to challenge \cite{ferino2026}. Other competencies depend on the assistant itself. Recognising a non-converging prompting loop and writing an instruction file for an agent have no counterpart in established practice. Read as a syllabus, Table~\ref{tab:frame} lists what students would need to learn. Section~\ref{sec:disc-oversight} discusses its emphasis on oversight.

One interview study of sixteen early adopters \cite{tabarsi2026} is linked to eleven of the fourteen competencies, so we checked whether the set depends on it. Even without that study, and with overlapping evidence grouped, \textbf{every competency still meets the two-source rule}. The 495 excerpts behind the set comprise 144 measured, 244 reported, 70 recommended and 37 cited observations. These categories describe the kind of evidence; they are neither a quality score nor an estimate of how common a practice is.

Experiments with students give a mixed picture. In a randomised comparison, students using ChatGPT made more correct vulnerability fixes, but also more incorrect ones \cite{nocera2026}. A within-subjects comparison found higher correctness with Copilot than with a human peer, but at the cost of more time and greater cognitive load \cite{salib2026}. Further studies describe how beginners and advanced students engage with an assistant \cite{mailach2025, long2025}. One candidate, ``choosing a prompting strategy'', did not qualify. Ardic et al.~reported no clear pattern in mutation scores and no significant difference in test smells across prompting approaches \cite{ardic2026}, so we found no basis for a separate competency in selecting a strategy to improve test quality. Practising testers and early adopters alike describe refining the prompt and its context (\mbox{C-04}) \cite{santana2025, tabarsi2026}.

Two competencies apply when working with the assistant stops paying off, either because its code is costly to fix or because further prompts no longer improve the result. The first is deciding whether to repair or discard generated code (\mbox{C-13}). In a study of code migration, one participant abandoned generated code they later judged correct but incomplete, while another persisted with hallucinated output \cite{omidvar2024}. Some data scientists weigh how long a fix would take \cite{mcnutt2023}. The second is recognising what one senior engineer called a ``prompting spiral'', in which further prompting fails to fix the issue (\mbox{C-06}) \cite{feng2026, kemell2025}. \mbox{C-05} differs in kind: the engineer writes for the machine to read, from an instruction file for an agent to a comment addressed to the assistant \cite{sun2026, kemell2025}. The evidence also includes reservations. Repository studies document disclosure of AI use (\mbox{C-14}) \cite{kashif2026, xiao2026}, yet ten of the fifteen data scientists interviewed by McNutt et al.\ cared more about output quality than how it had been produced \cite{mcnutt2023}.

\steAnswerBox{\rqonea{}}{The reviewed literature supports fourteen competencies, thirteen specific to AI-assisted software development. All fourteen meet the two-source rule even when the most widely linked study is excluded. Their evidence mixes measured, reported, recommended and cited observations, including contrary ones.}

\subsection{Representation in SWEBOK v4 and CS2023 (\rqoneb{})}
\label{sec:rq1-guidelines}

We read both documents in full, including the chapters surrounding the CS2023 Body of Knowledge. Their topics and learning outcomes determine whether a competency is stated. We also compare their broader guidance with the competencies in Table~\ref{tab:frame}.

\emph{SWEBOK v4.} The Guide says little about generative AI: it never uses the word ``generative'' and mentions large language models in only one passage. AI and machine learning appear in a foundation topic (Computing Foundations 9). Its final subtopic, 9.6, describes uses of AI in software engineering, including test case generation and vulnerability analysis, and asks engineers to remain aware of the uncertain, stochastic behaviour of these techniques. Software Construction \S5.1 lists AI-assisted programming among the features of a modern IDE, where programmers prompt the tool, then review and integrate its output. Both passages describe activities, the second those behind \mbox{C-04}, \mbox{C-07} and \mbox{C-12}, but do not say what learners should be able to do or by what criterion. Under our rule, therefore, no topic states any of the thirteen AI-specific competencies. Nor does any topic state \mbox{C-11}, since Software Maintenance names program comprehension but does not specify a learner action.

\emph{The CS2023 Body of Knowledge.} Generative models appear in the Artificial Intelligence area, in its units on machine learning (AI-ML) and society, ethics and the profession (AI-SEP). In the SE area, an SE-Tools KA Core topic lists ``ML-powered code assistants'' among IDE facilities, but the unit's outcome on tool selection does not mention AI tools. Two other entries are Non-core: program generation through generative AI (FPL) and prompt programming (SPD). The latter mentions prompting but does not specify a student action. AI-SEP discusses the pitfalls of generative models but does not specify a decision about a development assistant. None of these entries gives a criterion for deciding whether another prompt is worthwhile (\mbox{C-06}), whether generated code should be repaired or replaced (\mbox{C-13}), or whether a generated test suite checks the required behaviour (\mbox{C-08}). Under the coding rule, the only competency stated is \mbox{C-11}, which is also the only one without an AI condition. It appears in an SE-Construction outcome asking students to ``describe the process of analyzing and implementing changes to a large existing code base'', which we interpret as referring to code written by others, as we did for the syllabus item \mbox{U-0902} (Section~\ref{sec:rq2}). If ``existing'' alone were not sufficient, CS2023 would state none of the fourteen.

\emph{CS2023 beyond the Body of Knowledge.} The report devotes a chapter to generative AI \cite[Ch.~4.3]{cs2023}. Its principles chapter asks readers to treat such material as ``thought exercises, not predictions'' \cite[Ch.~2.1]{cs2023}. The chapter expects learning to program to shift ``towards learning to program by prompting, comprehending, verifying, editing, modifying, adapting, and testing code'', places responsibility for verifying correctness on the user, and says the technology's limitations ``must be discussed''. Its Software Engineering entry adds that effective use of assistants ``requires a deeper investment in design and code comprehension''. Compared with the competencies in Table~\ref{tab:frame}, two of its passages correspond directly to a competency's central action: verification (\mbox{C-07}) and comprehension of code written by others (\mbox{C-11}). Three correspond only partially (\mbox{C-02}, \mbox{C-04}, \mbox{C-12}), because the chapter names activities such as prompting without specifying the judgement required by the competency. The discussion of limitations provides knowledge underlying \mbox{C-01} and \mbox{C-10}, without stating either judgement. We found no matching action for the remaining seven. The chapter does not attach any of this material to a knowledge unit, topic or learning outcome. For an instructor aligning a course with CS2023, the consequence is practical: a course can cover every CS Core topic in the Software Engineering area and still never ask students to assess a generated test suite or decide whether to rewrite generated code.

\steAnswerBox{\rqoneb{}}{Neither SWEBOK v4 nor the CS2023 Body of Knowledge lists any of the thirteen AI-specific competencies among its topics or learning outcomes. CS2023 states the general competency \mbox{C-11} if ``an existing code base'' is read as code written by others. Its separate guidance on generative AI discusses two of the fourteen actions directly (\mbox{C-07}, \mbox{C-11}) and three in part (\mbox{C-02}, \mbox{C-04}, \mbox{C-12}).}

\subsection{Competencies Stated in Course Syllabi (\rqtwo{})}
\label{sec:rq2}

\textbf{Few courses explicitly state these competencies.} Ten of the 109 course documents include an item stating at least one competency, and six of those link a competency to AI. The other four state only \mbox{C-11}, understanding code written by someone else, with no reference to AI. Across the corpus, \textbf{14 of 1,816 items (0.77 per cent) state a competency}. Eleven are learning objectives. Three items carry two codes each, giving 17 codes in total. \mbox{C-01} (7 items) and \mbox{C-11} (5) account for most of them. \textbf{Eight competencies are stated in no item}: splitting work for an assistant (\mbox{C-02}), protecting confidential material (\mbox{C-03}), writing for an assistant to read (\mbox{C-05}), knowing when to stop prompting (\mbox{C-06}), judging generated tests (\mbox{C-08}), adapting generated code to the project (\mbox{C-12}), deciding whether to repair or rewrite generated code (\mbox{C-13}), and recording the AI contribution (\mbox{C-14}). Stricter and more generous counts, documented in the replication package, range from 6 to 45 items. These figures count published statements; they measure neither teaching time nor assessment weight. In 99 of the 109 courses, students reading the published topics and learning objectives would find none of the fourteen competencies, not even the ability to understand code written by someone else.

\emph{Breadth of the sampled courses.} The sampled courses cover the areas where these competencies belong. Under the pass-1 mapping, the median course spans six SWEBOK knowledge areas (range 1--13), and 95 of the 109 courses span at least three. At least one item maps to Design in 68 courses; to Testing and Process in 65 each; to Construction in 59; to Professional Practice in 58; and to Requirements in 55. Testing provides the clearest example: 65 courses include at least one item on software testing, yet none of the 109 courses asks students to judge AI-generated tests (\mbox{C-08}).

\emph{Borderline cases.} Three items required judgement calls, as documented in the package. First, a line asking students to document their AI use (\mbox{NA-43}) appears in the course policy. We treated it as policy, so it does not count for \mbox{C-14}. Second, the objective ``Explain the use and limitations of AI to automate and augment software engineering workflow'' (\mbox{U-0581}) was coded \mbox{C-01}, in accordance with the coding rule. Third, ``Analyze, document and optimize an existing program'' (\mbox{U-0902}) was coded \mbox{C-11}, interpreting ``existing'' as referring to code written by others. If decided differently, the second case would leave thirteen matching items across the same ten courses, and the third would leave thirteen items across nine courses.

\emph{Placement of the corpus in the reference documents.} Pass~1 shows that SWEBOK v4 and CS2023 can place almost every item. SWEBOK v4 leaves only 6 of the 1,816 items unmapped, such as announcements of guest speakers. CS2023 leaves 156 unmapped; 144 concern lifecycle models, agile methods, and process improvement, for which it has no dedicated knowledge unit under our mapping.

\subsection{AI-Use Policies and Stated Competencies (\rqtwo{})}
\label{sec:rq2-policy}

\textbf{Course documents say more about whether students may use AI than about what they should learn to do with its output.} Twenty-six of the 109 documents, representing 15 institutions, set out an AI-use policy. By comparison, ten documents from ten institutions state a competency, and six from six institutions link one to AI. Of the 26 policies, 11 permit use under conditions, 2 permit it without conditions, 7 require disclosure, 5 are classified as prohibitive, and 1 mandates use.

AI also appears in teaching content, though seldom as something students are required to learn to do. Seventeen documents from 16 institutions mention AI in a topic or learning objective under the term lists, and four also include a policy. Some mentions do not concern AI coding assistants; for instance, one item announces an AI tutor for the module (\mbox{U-0471}). Policies and stated competencies also appear in different courses: only two of the 26 courses with a policy state a competency, while eight of the ten courses that state one have no policy. Policies are largely North American: 23 of the 59 North American courses carry one, and 12 mention AI in a topic or objective, compared with three and five, respectively, among the other 50 courses (Section~\ref{sec:threats} discusses the confound).

\steAnswerBox{\rqtwo{}}{Ten of 109 software engineering course documents state a competency, in 14 of 1,816 items (0.77 per cent), and six link one to AI. Eight competencies are stated nowhere. Twenty-six documents set out an AI-use policy and 17 mention AI in a topic or objective, from 15 and 16 institutions respectively.}

\subsection{Proposed Teaching Locations (\rqthree{})}
\label{sec:rq3}

We built the placement map in two steps. While answering \rqoneb{}, we recorded, for each competency, the entry in each reference document that came closest to it. For \rqthree{}, we asked a different question of each document: where could a course teach the competency within its existing topics? We identified at least one location in SWEBOK v4 and one in CS2023, recorded the tier of each CS2023 entry, and classified each competency's route as direct or tentative, as defined below.

Table~\ref{tab:placement} presents the resulting map. For each competency, it lists the proposed locations in both documents, identifies each CS2023 entry as a topic (T) or an illustrative learning outcome (LO), and gives its tier. A route is \emph{direct} if at least one listed location already addresses the competency's central activity, so that a course would add the AI-assisted context. It is \emph{tentative} if the locations provide only facilities or background knowledge. A direct route need not mention AI, and it says nothing about current classroom practice. Ten routes are direct. For example, code review and testing address the central activities of \mbox{C-07} and \mbox{C-08}; coding conventions and reusing external assets do so for \mbox{C-12}; and decisions about repairing or replacing software do so for \mbox{C-13}. Of the four tentative routes, \mbox{C-01} relies on an outcome about describing tool-selection issues; \mbox{C-04} and \mbox{C-06} rely on a list of IDE facilities; and \mbox{C-10} relies on discussion of deployed-model pitfalls and domain-specific validation, which we interpret as an opportunity to discuss scrutiny in light of the stakes.

\begin{table*}[t]
\caption{Proposed teaching locations for the fourteen competencies in SWEBOK v4 and CS2023. A superscript D marks a direct route and a superscript T a tentative one. In the last column, T identifies a CS2023 topic and LO an illustrative learning outcome; the tier (CS = CS Core, KA = KA Core, NC = Non-core) applies to that entry. These locations are our proposals. They do not show that a reference document states the complete competency. CF 9.6 is SWEBOK's Computing Foundations subtopic on AI and software engineering.}
\label{tab:placement}
\centering
\footnotesize
\setlength{\tabcolsep}{4pt}
\rowcolors{2}{white}{gray!15}
\begin{tabular}{@{}l>{\raggedright\arraybackslash}p{0.215\textwidth}>{\raggedright\arraybackslash}p{0.285\textwidth}>{\raggedright\arraybackslash}p{0.405\textwidth}@{}}
\toprule
ID & Competency (short name) & Proposed SWEBOK v4 topic & Proposed CS2023 entry (tier) \\
\midrule
\mbox{C-01}\textsuperscript{T} & Where an assistant is appropriate & Professional Practice; CF 9.6 & SE-Tools LO6, tool selection (KA) \\
\mbox{C-02}\textsuperscript{D} & Decomposition for delegation & Design; Management (planning) & SE-Design T2a.i/T2c (CS); SE-Teamwork T5, team processes (CS) \\
\mbox{C-03}\textsuperscript{D} & Confidentiality in prompting & Security; Professional Practice & SEP-Privacy T1 (CS); SEC-Foundations T1 (CS) \\
\mbox{C-04}\textsuperscript{T} & Context construction & Constr.\ \S5.1 (IDEs) & SE-Tools T7, IDE facilities (KA); SPD-Interactive T2, prompting (NC) \\
\mbox{C-05}\textsuperscript{D} & Writing for an AI assistant to use & Constr.\ \S3.3 (coding); Config.\ Management & SE-Construction T2, documentation (CS) \\
\mbox{C-06}\textsuperscript{T} & Recognising when to stop prompting & Constr.\ \S2.2 (planning) & SE-Tools T7, IDE facilities (KA) \\
\mbox{C-07}\textsuperscript{D} & Verification of generated code & Testing; Quality; Constr.\ \S5.1 & SE-Validation T8a, code reviews (KA) \\
\mbox{C-08}\textsuperscript{D} & Adequacy of generated tests & Testing \S4.2 (evaluation of the tests) & SE-Validation T6b, test coverage, and T8d, coverage trade-offs (KA) \\
\mbox{C-09}\textsuperscript{D} & Security of generated code & Security \S4.4, \S5.1 & SEC-Coding T1, common weaknesses (CS); SE-Design T12 (NC) \\
\mbox{C-10}\textsuperscript{T} & Calibrated reliance & Testing; CF 9.6 & AI-SEP T2b, LLM pitfalls (CS); SE-Validation T9c, domain V\&V (KA) \\
\mbox{C-11}\textsuperscript{D} & Comprehension of code written by others & Maintenance \S4.1 (program comprehension) & SE-Construction LO9, changes to a large code base (KA) \\
\mbox{C-12}\textsuperscript{D} & Adaptation of generated code & Constr.\ \S3.3 (coding), \S3.5 (reuse) & SE-Construction T7, libraries by others (KA) \\
\mbox{C-13}\textsuperscript{D} & Repair or discard of generated code & Maintenance \S4.2; Economics (replacement decisions) & SE-Refactoring T3d, technical debt (KA) \\
\mbox{C-14}\textsuperscript{D} & Disclosure of the AI contribution & Configuration Management & SE-Tools T1, version control (CS); SEP-IP T5 (CS) \\
\bottomrule
\end{tabular}
\end{table*}

\begin{figure*}[!t]
\begin{minipage}[t]{\dimexpr(\linewidth-\columnsep)/2\relax}
\steTaskBox{Task 1 (testing course): What do the AI-generated tests miss?}{%
\textbf{Proposed outcome.} \emph{Given a requirement and a passing AI-generated test suite, identify a required behaviour that the suite does not exercise, and write a test that reveals a defect in that behaviour.}
\par\smallskip
\textbf{Setup.} Take a bank account as an example. The requirement states that a withdrawal above the balance must be refused and the balance left unchanged. The instructor hands out AI-generated code with a fault in that case, together with an AI-generated suite that passes because every test withdraws less than the balance.
\par\smallskip
\textbf{What students do.} They list the behaviours that the requirement demands, check which of them the tests cover, and write a test for the missing case.}{%
\textbf{Two separate marks}\\
\textbf{\mbox{C-08}}\enspace Did the student find that no test withdraws more than the balance?\\
\textbf{\mbox{C-07}}\enspace Does the new test expose the fault?\\[2pt]
A student may see the gap in the suite and still write a test that misses the defect, so each earns its own credit.}
\end{minipage}\hfill
\begin{minipage}[t]{\dimexpr(\linewidth-\columnsep)/2\relax}
\steTaskBox{Task 2 (maintenance course): Repair or replace generated code?}{%
\textbf{Proposed outcome.} \emph{Given AI-generated code that violates a requirement, compare the cost and risk of repairing it with those of replacing it, choose an approach, and explain what evidence would change the choice.}
\par\smallskip
\textbf{Setup.} The instructor hands out an AI-generated module and the requirement it violates, and collects each student's demonstration of the failure. Only then does the whole class receive the same failing example, prepared in advance.
\par\smallskip
\textbf{What students do.} They first show where the module fails. Starting from the shared example, they then argue for a local repair or for a replacement.}{%
\textbf{Two separate marks}\\
\textbf{\mbox{C-07}}\enspace Did the student demonstrate the failure before seeing the shared example?\\
\textbf{\mbox{C-13}}\enspace Did the student compare cost and risk, justify the choice, and say what evidence would change it?\\[2pt]
A student who missed the failure may still decide well once it is known.}
\end{minipage}
\end{figure*}

Some placements would build on content already taught, while others would require new material. In either case, the programme would need to add explicit learning outcomes and assessment. A dedicated course is another option.

\steAnswerBox{\rqthree{}}{The proposed map gives each competency at least one existing location in both SWEBOK v4 and CS2023. The CS2023 entries span all three tiers. Ten routes are direct, and those for \mbox{C-01}, \mbox{C-04}, \mbox{C-06} and \mbox{C-10} are tentative. These classifications express our interpretation of curricular fit.}

\section{Discussion}
\label{sec:discussion}

Taken together, the results only partly answer the instructor's question. The literature identifies what students need to learn, but the reference documents state little of it in their topics and outcomes, and few courses state any of it. Four findings outline this gap and what an instructor could add.

\subsection{AI-Use Policies and Learning Outcomes}
\label{sec:disc-regulation}
\finding\textbf{Finding 1: Course documents more often specify whether students may use AI than what they must be able to do with its output.} Twenty-six course documents set out a policy, and ten state any of the fourteen competencies. Only two do both. A policy and a learning outcome do different work. A policy tells students what they may submit and what they must declare, whereas an outcome tells them what they will be taught and assessed on. A student may thus be required to check or document generated code with no outcome describing what a good check or record looks like, and no assessment showing whether they can produce one. \mbox{NA-43} illustrates the point, as its policy asks students to document their AI use while none of its items states \mbox{C-14}. \implication\textbf{For the 21 courses that permit use, the policy is a natural starting point: each permission could specify what students should be able to do with the tool and where the course teaches and assesses those skills.}

\subsection{Where the Competencies Could Be Taught}
\finding\textbf{Finding 2: Most of the fourteen competencies align with topics instructors already teach.} For ten of them, an established topic addresses the central activity (Section~\ref{sec:rq3}). A testing course could add the judging of generated tests (\mbox{C-08}), a maintenance course the choice between repairing and rewriting generated code (\mbox{C-13}), a security course the detection of weaknesses in generated code (\mbox{C-09}), and a course that teaches version control the recording of what the tool contributed (\mbox{C-14}). In each case, the instructor states the competency as a learning outcome and assesses it using AI-generated material. Our data do not explain why course documents leave the competencies unstated. Syllabi may lag behind the tools or follow their reference documents, whose topics and outcomes state none of the thirteen AI-specific competencies. The competencies may also be taught without being declared (Section~\ref{sec:threats}).

\subsection{Human Oversight in AI-Assisted Development}
\label{sec:disc-oversight}
\finding\textbf{Finding 3: Oversight dominates the set, and this can be interpreted in two ways.} On our reading, twelve of the fourteen competencies concern decisions about an assistant's involvement: whether to use it at all (\mbox{C-01}), how to divide the work (\mbox{C-02}), what context to give it (\mbox{C-03}, \mbox{C-04}), how to judge its output (\mbox{C-07}, \mbox{C-08}, \mbox{C-09}, \mbox{C-10}), what to do with that output (\mbox{C-12}, \mbox{C-13}), when to stop prompting (\mbox{C-06}) and how to record its contribution (\mbox{C-14}). The pattern may reflect the accountability described in Section~\ref{sec:intro}. This may also reflect the literature: many practice studies examine AI-assisted development through its failures, either mining weaknesses in generated code \cite{fu2025} or reporting problems with reliance \cite{sergeyuk2026}. A set built from these studies inherits their focus on errors. We did not classify every study by its emphasis, so this second reading remains an interpretation. The set should therefore inform curriculum review, but should not be treated as a complete curriculum.

\subsection{Distribution Across Course Levels}
\finding\textbf{Finding 4: In this sample, items linking a competency to AI are found mostly in advanced courses.} The ten such items comprise three in two of the 52 core undergraduate courses (\mbox{EU-17}, \mbox{NA-43}) and seven in four of the 57 advanced, elective or graduate courses, among them a seminar on AI and software engineering that contributes three (\mbox{EU-03}). The four \mbox{C-11} items without a reference to AI sit in four other core courses. Core courses thus provide general capabilities that may transfer to generated code, while most outcomes that explicitly mention AI appear in electives that not every student takes. This raises a sequencing question for curriculum design: if AI-related competencies are introduced only in electives, students may encounter assistants in their core project work before any course has defined what they should be able to do with them. However, the comparison is small, and because we sampled courses, we cannot say what students in any programme encounter.

\subsection{Two Proposed Assessments of AI-Generated Tests and Code}
\label{sec:disc-tasks}
An instructor adding a competency to a course needs an outcome to specify and a task to demonstrate it. Practising testers describe reviewing and validating the tests that an LLM generates \cite{santana2025}. When generated code turns out to be wrong, practitioners weigh the time that a fix would take \cite{mcnutt2023}. They have also been observed to abandon sound output as well as to persist with unsound output \cite{omidvar2024}. No course in our sample asks students to make either judgement. We therefore offer two illustrative tasks, one for a testing course and one for a maintenance course (see the two boxes). Each pairs a learning outcome, phrased as it might appear in a syllabus, with a task to assess it and two marks that are awarded separately.

An instructor who also collects the students' prompts can extend Task~2 to \mbox{C-06}, since recognising that further prompts no longer help differs from deciding what to do with the code. Whether the fourteen competencies are distinct abilities in students, and whether practising one helps develop another, remains an open question. Evaluating either task would also require showing how much class time and preparation it takes.

\subsection{Implications for Instructors}
Our results suggest a first step that fits within an existing course, summarised in the box below. Each instructor will adapt it to the course at hand. A low-stakes exercise is a sensible way to try a new outcome before it counts towards the grade.

\steSummaryBox{\icon{\faChalkboardTeacher}\ What an Instructor Could Add Now}{Start small by choosing one or two competencies whose topics are already taught in the course (Table~\ref{tab:placement}). State each as a learning outcome, as described in Section~\ref{sec:disc-tasks}, so students understand what is expected of them. Assess each competency using AI-generated material, and mark it separately from code correctness.}

Across an entire programme, curriculum committees face the same questions as instructors: which competencies to specify, which courses to include them in, and how to assess them. The order in Table~\ref{tab:frame} offers one way to distribute the competencies across courses.

\section{Threats to Validity}
\label{sec:threats}

\emph{Construct validity.} The competency set can only be as complete as the literature it draws on. Because one screener reviewed the records, some abstracts were missing, and other records were screened by title alone, the review's recall is unknown, although the released term lists make the screening reproducible. We extracted no competencies from the full texts of the education venues, which may have led us to miss classroom evidence. Requiring a DOI to resolve at screening may also have biased selection. The competencies are narrower than the topics and outcomes in either reference document, so the low number of formal matches reflects both our strict rule and the documents themselves. For \rqthree{}, the map does not assess feasibility, teaching time, staff preparation, or learning.

\emph{Internal validity.} A syllabus reflects only what an instructor chose to publish. Along the chain from reference document to syllabus to classroom to student, our corpus captures only the syllabus; therefore, the results describe declared content.

\emph{External validity.} The population comprises the publicly retrievable subset of current syllabi. Because institutions were selected purposively, the sample cannot support estimates for any national system. Availability reflects institutional infrastructure, and a course may cover material that its syllabus does not publish. Cross-regional comparisons are also confounded by genre: they compare instructor-authored syllabi in North America with institutionally templated catalogue entries in Europe, which may provide only a brief description of content, aims, outcomes, and examination. Course titles and levels also differ in meaning across national systems.

\emph{Reliability.} One person screened the literature and coded the corpus, beginning with preliminary codes prepared with AI assistance (Section~\ref{sec:method-coding}). No second human coder assessed the decisions, so we report no agreement statistic. Independent coding of a stratified sample that includes negative items remains the appropriate remedy, and the released materials make this possible. The stricter and more generous counts of Section~\ref{sec:rq2} illustrate how selected decisions affect the observed matches, but they cannot identify a systematic omission. Because matches are rare, missed matches matter more than false positives. If 18 of the 1,802 items coded negative were missed matches, about one per cent, the count would rise from 14 to 32 of 1,816 items (1.76 per cent). Those misses could all be in the ten courses already represented, or in as many as 18 additional courses. We do not know how many matches were missed. Only 71 items were coded again under the final codebook of fourteen competencies. Items that refer to AI in other words were not reassessed, and even the most generous count cannot capture a missed competency in an item that does not mention AI. On one narrower point, the data are reassuring: the three competencies added later yielded no matches, so restricting the coding to the eleven original codes leaves the 14 matches in ten courses unchanged.

\section{Conclusion}
\label{sec:conclusion}

This paper asked what a software engineering course should teach students who write code with AI coding assistants. The literature we reviewed supports fourteen competencies, thirteen of which are specific to working with AI. Neither SWEBOK v4 nor CS2023 includes these thirteen in its topics or learning outcomes, and only ten of the 109 courses state any of the fourteen. Eight competencies, including judging generated tests and deciding whether to repair generated code, are not stated in any course, while 26 courses publish an AI-use policy.

The established guidance therefore leaves instructors largely on their own. Our answer is the list in Table~\ref{tab:frame}. Ten competencies can be introduced through topics courses already teach, such as testing, maintenance, security, and version control. We proposed a place for each competency and two assessment tasks with learning outcomes phrased for a syllabus. A syllabus can require students to check generated code without specifying what a satisfactory check looks like. Instructors can begin by pairing each requirement with a learning outcome and asking what work would demonstrate it.

\emph{Future research.} Our data describe declared curricula at a single point in time, while programmes are revising their courses \cite{fein2026}. Re-coding the same courses with the released codebook and an independent second coder would show whether declared coverage increases. A second direction is to examine how competencies relate to one another, for example, whether verification practice transfers to repair decisions, which could suggest a progression for courses to follow. A third direction is to extend the competency set beyond oversight by studying engineers who routinely build software with generative tools.

\section*{Data Availability}

The data, codebook and scripts behind every result are available on Zenodo as version 1.0 (\url{\artifacturl}).

\section*{Acknowledgment}

This work is supported by the Innovation Fund Denmark for the project AI4SE1DK (4354-00006B). Generative AI tools assisted with data preparation and preliminary coding, as documented in the replication package, and with the readability of this article. All analytical decisions are the author's own.

\bibliographystyle{IEEEtran}
\bibliography{references}

\end{document}